\documentclass[sn-basic]{sn-jnl}

\usepackage{graphicx}%
\usepackage{multirow}%
\usepackage{amsmath,amssymb,amsfonts}%
\usepackage{amsthm}%
\usepackage{mathrsfs}%
\usepackage[title]{appendix}%
\usepackage{xcolor}%
\usepackage{textcomp}%
\usepackage{manyfoot}%
\usepackage{booktabs}%
\usepackage{algorithm}%
\usepackage{algorithmicx}%
\usepackage{algpseudocode}%
\usepackage{listings}%
\usepackage{xcolor} 

\theoremstyle{thmstyleone}%
\theoremstyle{thmstyletwo}%

\theoremstyle{thmstylethree}%

\usepackage{subcaption}
\usepackage[percent]{overpic}

\begin{document}

\title[DL-based De-noising of GRACE Data]{De-noising and Signal Separation in GRACE-type Temporal Gravity Data Using Deep Learning}

\author*[1]{\fnm{Betty}\sur{Heller-Kaikov}}\email{beheller@ethz.ch}

\author[2]{\fnm{Marius} \sur{Schlaak}}\email{marius.schlaak@utoulouse.fr}

\author[3]{\fnm{Roland} \sur{Pail}}\email{roland.pail@tum.de}

\author[1]{\fnm{Benedikt} \sur{Soja}}\email{soja@ethz.ch}

\affil*[1]{\orgdiv{Institute of Geodesy and Photogrammetry}, \orgname{ETH Zurich}, \orgaddress{\street{Robert-Gnehm-Weg 15}, \city{Zurich}, \postcode{8093}, \country{Switzerland}}}

\affil[2]{\orgdiv{Université de Toulouse, LEGOS (CNES, CNRS, IRD, UT)}, \orgname{OMP}, \orgaddress{\street{14, avenue Édouard Belin}, \city{Toulouse}, \postcode{31400}, \country{France}}}

\affil[3]{\orgdiv{School of Engineering and Design}, \orgname{Technical University of Munich}, \orgaddress{\street{Arcisstraße 21}, \city{Munich}, \postcode{80333}, \country{Germany}}}


\abstract{Time-variable gravity data from the Gravity Recovery and Climate Experiment (GRACE) and its successor GRACE Follow-On (GRACE-FO) contain many superimposed mass change signals and strong correlated noise. Conventional processing suppresses the noise by smoothing filters and removes non-targeted signals using physical background models. Since filtering leaves residual noise and attenuates small-scale signals, and background model errors propagate to the extracted target signal, we explore an alternative strategy based on deep learning (DL) that jointly de-noises the data and separates the individual signals. The multi-channel U-Net algorithm co-estimates the noise together with terrestrial water storage (TWS), ice mass and barystatic sea level signals from unfiltered GRACE-type Level 2B data in one step, relying on pattern recognition in the space domain. The characteristic spatial patterns of each component are learned through supervised training on signals from the ESA Earth System Model and a numerically simulated noise component including the main error sources of monthly GRACE solutions. Tested on unfiltered GRACE-FO Level 2B data from 2020, the trained algorithm reduces open-ocean noise amplitudes by 63--96\% compared to VDK-filtered solutions. The predicted signal components are consistent with established Level 3 products at large spatial scales and in the time domain, while preserving more signal energy for TWS features of 440 km half-wavelength and smaller and better localizing intra-annual ice mass changes in Greenland than corresponding GravIS Level 3 products. Trained on suitable simulated noise patterns, the algorithm could also be applied to data of future satellite gravity missions.}

\keywords{GRACE, signal separation, de-noising, machine learning}

\maketitle

\section{Introduction}\label{sec:Introduction}

Temporal gravity data from the Gravity Recovery and Climate Experiment (GRACE, \citet{Tapley_2004}) and GRACE Follow-On (GRACE-FO, \citet{Landerer_2020}) satellite missions reflect mass redistribution in the Earth system. The observed signals include variations in terrestrial water storage (TWS) on the continents, ice mass changes of the Greenland and Antarctic ice sheets and continental glaciers, and barystatic sea level changes \citep{Chen_2022}. Depending on the processing level, the data can also include signals from large earthquakes, Glacial Isostatic Adjustment (GIA), and atmospheric and oceanic processes \citep{Jaeggi_2026}. GRACE and GRACE-FO data (referred to as GRACE data in the following text) therefore provide insight into the dynamics of many geophysical subsystems. Among other applications, they have become crucial for monitoring climate change \citep{Tapley_2019, Velicogna_2020}, natural disasters such as floods and droughts \citep[e.g.,][]{Reager_2014, Rodell_Li_2023}, and freshwater resources \citep{Rodell_2018, Rodell_2023}. Given their more than two-decade record and wide range of applications, these missions are of great societal relevance \citep{Pail_2015}.

Due to the integral nature of gravity measurements, GRACE data reflect the superposition of several mass redistribution signals; in addition, they contain a strong noise component \citep{Wahr_1998,Swenson_2006}. Therefore, any downstream application of GRACE data requires de-noising and the separation of the signal of interest from other contributions \citep{Chen_2022,Springer_2026}.

GRACE data are usually processed in a multi-step processing pipeline to compute user-friendly, so-called Level 3 data products, from raw GRACE instrument data \citep{Jaeggi_2026}. This pipeline includes several signal extraction and de-noising strategies. The extraction of signals of interest is usually done by masking, leakage correction techniques, or externally modeling non-targeted signals using physical background models and subsequently subtracting them from the data. An example is the de-aliasing step during Level 1B-to-2A data processing, where tidal ocean signals and non-tidal atmosphere and ocean signals are reduced from the data, to avoid aliasing effects in the computed monthly gravity fields \citep{Shihora_2022_AOD}. Another example is the subtraction of GIA signals during Level 2A-to-2B processing \citep{Eicker_2024,Hightower_2026}. Suppressing the strong correlated noise in the data is usually done by applying filters during Level 2A-to-2B processing \citep{Kusche_2007,Horvath2018_VDK}.

Although the described methods for signal separation and de-noising are well-established and have allowed a vast number of applications of GRACE data, they still have limitations \citep{Chen_2022}: While state-of-the-art de-noising filters separate signals and noise based on the variance-covariance information of the colored GRACE noise, they still lead to an imperfect separation between signals and noise, partly leaving noise in the data and partly suppressing small-scale signals in the data \citep{Klees_2008,Vishwakarma_2016,Gauer_2023}. Also, errors of physical background models used to reduce non-targeted signals are propagated to the estimated signals of interest (cf. \citet{Loomis_2012,Flechtner_2016} regarding the propagation of the errors of de-aliasing background models, and \citet{Eicker_2024} regarding the impact of GIA model errors). Although considerable progress has been made to mitigate this effect, e.g., by introducing stochastic models for the background model errors to the data processing \citep{Kvas_2019}, model errors of de-aliasing models are considered one of the main drivers of the error budget of GRACE monthly gravity field models \citep{Shihora_2024_AOe07,Abrykosov_2021,Abrykosov_2025}. 

In addition to recent developments in the GRACE data processing chain based on standard statistical methods, several studies have demonstrated the benefit of deep learning (DL) techniques for signal recovery from GRACE data:

Convolutional neural network (CNN) based approaches for downscaling GRACE-derived TWS by combining it with complementary information from hydrological models and further observations are presented by \citet{Irrgang_2020} in a simulation setup, and by \citet{Gou_2024_TWS} based on real GRACE Level 3 data. \citet{Zhang_2023} use a CNN to correct leakage effects in TWS derived from filtered GRACE Level 2 data. While these studies demonstrate the strength of DL approaches for extracting information from GRACE data, their ability to exploit the full information content of GRACE data is limited by the use of already filtered or regularized data products as input.

Regarding the de-noising of GRACE data, \citet{Piretzidis_2018} propose a machine-learning-based classification of spherical harmonic (SH) orders affected by correlated errors, so that the conventional decorrelation filter is applied only where needed and unnecessary signal attenuation is avoided. Here, the machine learning method only guides a conventional filter rather than performing the de-noising itself. Promising results for de-noising and TWS recovery directly from unfiltered GRACE Level 2 data using DL are presented by \citet{Chen_2025_DL_TWS}. However, since this study uses conventional GRACE Level 3 products as training targets, its approach learns to reproduce standard Level 2-to-3 processing and cannot be expected to outperform it.

To our knowledge, DL has not yet been used to jointly de-noise and separate signals in unfiltered GRACE Level 2 data without relying on conventional GRACE Level 3 products as training targets, nor have such results been benchmarked against state-of-the-art data products. We address this gap by exploring the usage of DL-based pattern recognition to better exploit the signal content of GRACE data for geophysical applications, complementing established processing methods.

Concretely, we build on the signal separation method presented in \citet{Heller_Kaikov_2025_UPLIFT,Heller-Kaikov_CAGEO_2026}. The method relies on learning characteristic patterns of the individual signal and noise components such that they can be co-predicted when given their sum.

\citet{Heller-Kaikov_CAGEO_2026} contains a detailed description of the algorithm and its hyperparameters. It demonstrates the performance of the separation framework at the example of separating simulated time-variable gravity signals caused by mass variations in the atmosphere and oceans, the continental hydrosphere, the cryosphere, and the solid Earth domain. The study reports relative RMS prediction errors of the four separated signal components between 19 and 67\%.

\citet{Heller_Kaikov_2025_UPLIFT} considers a synthetic setup that includes forward-modeled satellite gravimetric noise as an additional component to be separated. It shows that the DL framework outperforms an equivalent classical statistical approach. Specifically, the recovery of a targeted temporally linear signal from an input sum of signals and noise was improved by one order of magnitude in terms of amplitude accuracy and by 94\% in terms of the recovery of the temporal trend.

\citet{Heller_Kaikov_2025_UPLIFT} and \citet{Heller-Kaikov_CAGEO_2026} demonstrate the good performance of the method both for signal separation and de-noising, at the example of separating simulated Level-2 GRACE-type weekly gravity fields. The present study extends the framework for real monthly GRACE-type data, such that it acts as a DL-based Level 2B-to-3 processing step that jointly performs de-noising and signal separation. The extension mostly regards the preprocessing of the real data and the testing of the trained network on them. Regarding the supervised training step, the setup is mostly similar to the previously mentioned simulation studies, the main adjustments being the consideration of monthly instead of weekly GRACE fields, and the exclusion of atmosphere and ocean and GIA signals since these are not contained in the considered GRACE Level 2B fields. The adapted method translates global latitude–longitude grids of the summed signals and noise into the individual hydrological, ice mass, barystatic sea level and noise components. 

The characteristic spatial patterns of these components are learned in a supervised training step from geophysical models and numerically simulated GRACE retrieval errors, after which the trained network is applied to real unfiltered GRACE Level 2B data. The resulting Level 3 data products for hydrological, ice mass and barystatic sea level signals are compared to corresponding data products provided by the Gravity Information Service portal (GravIS, \citet{Gravis_paper}), which are based on the same GRACE Level 2B input data. As additional reference data products, a downscaled GRACE data fusion product \citep{Gou_2024_TWS}, a GRACE mascon product \citep{Save_2016_Mascon_data} and an altimetry data product \citep{Altimetry_data} are used. The de-noising performance is compared against VDK-filtered products \citep{Gravis_L2B_data}.

Our approach addresses the main limitations of conventional processing techniques employed during the standard multi-stage GRACE processing chain: First, co-estimating the noise based on its characteristic patterns instead of suppressing it by a smoothing filter can help preserving small-scale signals while effectively removing the correlated GRACE noise. Second, the signals of interest are extracted based on learned patterns rather than by applying conventional signal extraction techniques such as masking, leakage correction, and subtracting non-targeted signals. In this study, we demonstrate the approach for Level 2B-to-3 processing, where it jointly de-noises the data and co-estimates hydrology, ice, and ocean mass change signals. In the longer term, the approach offers a further benefit when applied at earlier processing stages: physical background models would then only be used to learn signal patterns during training, not as explicit reduction models applied to the real data, which would reduce the direct propagation of their errors into the separated signals. In the present study, errors of the de-aliasing and GIA models applied during Level 1B-to-2A and 2A-to-2B processing, respectively, still remain in our input data. Applying the approach at earlier processing stages is a perspective for future work.

Our results show benefits of the proposed DL method both in terms of noise reduction over the oceans relative to the VDK filtering method, and in terms of the preservation of small-scale TWS and ice mass signals relative to the corresponding GravIS products. The latter we mainly attribute to the avoidance of smoothing filters. The produced GRACE Level 3 data for hydrological signals, ice mass signals and barystatic sea level signals are provided as datasets to be explored by the community. Their sum can be considered as de-noised GRACE data products usable for downstream applications.

The remainder of this paper is structured as follows: Section \ref{sec:Data} provides an overview of the synthetic and real data products used in our study. Details of the method are given in Section \ref{sec:Methods}, after which Section \ref{sec:Results} presents our results. Section \ref{sec:Discussion} discusses our findings, and Section \ref{sec:Conclusions_outlook} finally provides our conclusion and an outlook to future work.

\section{Data}\label{sec:Data}

\subsection{Synthetic data}\label{subsec:Data_sim}

For training our separation network in a supervised way, representative training data for the individual gravity signal and noise components contained in unfiltered GRACE Level 2B data are needed. This allows us to co-estimate all signal and noise components in the testing step, as described in Section \ref{sec:Methods}.

As training data for the gravity signal components, we use the temporal gravity data given by the most recent version of the ESA Earth System Model (ESM) 3.0 \citep{ESM3_paper}. Specifically, we consider the hydrology layer, H, the ice mass layer, I, and the barystatic sea level layer, B. 

The ESM H layer is based on the OS LISFLOOD hydrological model \citep{Van_Der_Knijff_2010}, using the ECMWF atmospheric reanalysis ERA5 as atmospheric forcing. It includes soil, groundwater, snow, and surface water components, disregarding the snow contributions in glaciated regions, which are included in the I layer. The ESM I layer is a combination of simulations for the Greenland and Antarctic ice sheets, several continental glaciers, and the Arctic permafrost. The ESM B layer is computed based on the continental signals of the A, H, and I layers, by solving the sea level equation, to achieve global mass conservation.

The other signal layers provided by the ESM 3.0 are not considered here, since they are either not contained in the real GRACE Level 2B input data, or have only small amplitudes compared to the considered signal components H, I, and B: Gravity signals due to non-tidal atmospheric and oceanic processes, as given by the ESM 3.0 A and O layers, are usually subtracted in the GRACE Level 1B-to-2A processing and therefore largely reduced by the Atmosphere and Ocean De-aliasing product AOD1B \citep{Shihora_2022_AOD}. The signal resulting from the GIA process, as given by the ESM 3.0 S layer, has been reduced from the GRACE data during Level 2A-to-2B processing. Earthquake signals, as given by the ESM 3.0 E layer, are neglected here, since no large earthquake (Sumatra-Andaman earthquake, 2004; Maule earthquake, 2010;  Tohoku-Oki earthquake, 2011) took place in our real-data testing year 2020. Other signals possibly extractable from GRACE Level 2B data, such as, e.g., remaining monthly averages of non-tidal atmospheric and oceanic signals, which could be modeled by the AOe07 component provided along ESM 3.0 \citep{Shihora_2024_AOe07} or the Atlantic Meridional Overturning Circulation (AMOC) and sedimentation signals as given by the ESM 3.0 D layer, are neglected here due to their smaller amplitudes relative to the above-listed dominant signals.

Since unfiltered GRACE Level 2B data also contain a strong correlated noise component, we use simulated retrieval errors of a GRACE-type gravity mission as training data for the noise component, N. Specifically, we use simulated Level 2 products \citep{Schlaak_2026_simulations_data,Schlaak_2026_simulations_preprint} that have been used for several impact studies of the Next Generation Gravity Mission (NGGM; \citet{Haagmans_2020,Daras_2024}) and Mass-change And Geosciences International Constellation (MAGIC; \citet{Daras_2024,Pfeffer_2026}) gravity missions. These noise realizations are computed as SH coefficient differences between true and predicted monthly gravity fields in a closed-loop simulation, employing realistic satellite orbits, instrument noise, and background model error assumptions. The resulting noise data therefore do not only cover instrument errors, but also the aliasing effects due to errors in the ocean tide and non-tidal atmosphere and ocean background models. The individual monthly SH coefficient sets representing the noise are the output of a Monte Carlo simulation procedure, in which satellite ground tracks and ESM-derived temporal gravity fields are shifted against each other in time to enable a large number of temporally decorrelated noise realizations. For our study, we randomly assign the resulting monthly noise data to our monthly time periods used for closed-loop training and testing.

The synthetic data for the H, I, B and N components are split in a subset used for training (years 2007-2018), a subset used for computing validation metrics during training as early-stopping criteria (year 2019), and a subset used for closed-loop testing of the trained algorithm (year 2020).

\subsection{Real data products}\label{subsec:Data_real}

In the real-data testing step, we use the monthly Level 2B GRACE-FO products for the year 2020 obtained from the Combination Service for Time-variable Gravity fields (COST-G, \citet{Gravis_L2B_data}) as input of the algorithm. Since our algorithm covers both the de-noising and signal separation steps, we use the unfiltered Level 2B data. These are given as monthly anomalous gravity fields parametrized in terms of SH coefficients of maximum degree and order (d/o) 90. They include temporal gravity signals due to continental hydrological variations, ice mass changes and ocean mass changes, as well as a strongly correlated noise component. Gravity signals due to tides, non-tidal processes in the atmosphere and oceans, and GIA processes are not contained in the Level 2B data, since these signals have been largely eliminated during previous processing stages \citep{Jaeggi_2026}. 

An inconsistency between the synthetic data used for training (cf. Section \ref{subsec:Data_sim}) and the real GRACE-FO test data is the degree-0 SH coefficient (total mass) $C_{00}$ of the input sum of signals: Since only the layers H, I and B of the ESM 3.0 are considered during training (cf. Section \ref{subsec:Data_sim}), the input samples used during training, which are formed as sum of simulated signal and noise components, contain a non-zero $C_{00}$ part (mass conservation in the ESM is only achieved when including the ESM A layer). This contrasts to the input of the real GRACE-FO data, in which the $C_{00}$ signal part is equal to zero, which enforces mass conservation by construction. To be consistent with the non-zero $C_{00}$ coefficient of the training data, we subtract the $C_{00}$ coefficient of the monthly average of the AOD1B atmosphere + ocean product, GAC \citep{GAC_coeffs}, to remove the time-variable global mean atmospheric mass from our real input data. This procedure is consistent with the description given by \citet{Chen2019}. However, we note that this modification does not significantly affect our findings.

A further mismatch between our synthetic training data and the real GRACE Level 2B data product is their spatial resolution: While the training data are resolved up to SH d/o 180 (d/o 120 for the noise component), the real data have a maximum SH d/o of 90. To avoid Gibbs and/or damping effects in the training data, we avoided additional preprocessing steps to reduce the spatial resolution of the training data by cutting and/or filtering their spectra (cf. Section \ref{subsec:Methods_data_prepro}). Regarding the interpretation of the separation results, we, however, note that their small-scale structures of SH degrees larger than 90 can be assumed to be inferred from the structures learned from the training data.

Despite the difference in spatial resolution mentioned above, the signal content covered by the ESM training data is expected to be sufficiently representative for application to real observations. Discrepancies between synthetic and real data are anticipated in the simulated noise component. While the simulations produce striping patterns that are representative of temporal aliasing and instrument noise, they do not capture all error sources present in real COST-G Level 2B monthly GRACE data, such as systematic errors introduced during Level 2A-to-2B processing. We expect that these effects mainly affect the recovery of large-scale signals and have little influence on the recovery of continent- and regional-scale signals.

The choice of using Level 2B data as input instead of the less processed Level 2A products for this study was made to have consistent input data as our Level 3 comparison data, which are based on the same Level 2B data products: As reference data for our predicted signal components, we use the COST-G Level 3 data products provided by \citet{Gravis_paper}. 

Specifically, we compare our predicted hydrological signals H with the terrestrial water storage data given by \citet{Gravis_paper} (hereafter referred to as GravIS TWS) as global 1-degree grids, at all continental grid points excluding Antarctica and Greenland. They have been derived from a combination of VDK2-, VDK3- and VDK5-filtered Level 2B coefficients \citep{Gravis_L2B_data}, which have been corrected for co-seismic deformations of megathrust earthquakes. After this correction, the SH coefficients are converted to surface mass anomalies in Equivalent Water Heights (EWH) following \citet{Wahr_1998}.

As reference signals for our predicted ice mass signals I, we use the gridded ice mass variations provided by \citet{Gravis_paper} for the Greenland ice sheet (hereafter referred to as GravIS ICE). These data are given on a polar-stereographic grid with 50-by-50 km grid spacing, in terms of surface mass densities in kg/m$^2$, which we convert to EWHs by dividing by a mean density of water. The data have been computed based on unfiltered Level 2B products \citep{Gravis_L2B_data} using the regional integration approach \citep{Swenson_2002}. This involves the use of GRACE error variance-covariance information and background mass change models to minimize the impact of GRACE errors and leakage effects on the final product.

Our predicted barystatic sea level signals B are compared to the gridded gravity-based barystatic sea-level pressure data provided by \citet{Gravis_paper} (hereafter referred to as GravIS barslv). They have been computed using a combination of the VDK5- and VDK2-filtered Level 2B products \citep{Gravis_L2B_data}, with the same earthquake correction applied as in the computation of the GravIS TWS product. Concretely, GravIS barslv represents the solution of the sea level equation, using the GRACE signals over the continents as input, after having restored the monthly averaged atmospheric signals over the continents. Thereby, they are largely consistent with the signal contained in the B layer of the ESM described in Section \ref{subsec:Data_sim}. The data are given as global 1-degree grids at oceanic grid points, in units of hPa. We convert the pressure values to EWHs by dividing by an average density of seawater and gravity acceleration.

The correction of the co-seismic earthquake signals applied in the processing pipeline of our reference GravIS TWS and barslv data is neglected in our processing, since we only consider intra-annual variations of the individual signals (cf. Section \ref{subsec:Methods_data_prepro}), and our test data year 2020 does not contain any of the three major earthquakes (see Section \ref{subsec:Data_sim}).

For evaluating the de-noising performance of our separation network, we use the VDK-filtered Level 2B products from \citet{Gravis_L2B_data} for comparison. These have been computed using the same processing steps as the unfiltered Level 2B that we use as input, with an additional intermediate step of applying anisotropic VDK-filters \citep{Horvath2018_VDK}. Products with varying filter strength are available, with increasing filter strengths from VDK8 to VDK1 \citep{Gravis_paper}. Generally, increasing the filter strength gives better suppression of the noise energy from the data, at the cost of stronger signal smoothing.

As additional GRACE data product, we consider the GRACE mascon product of the Center for Space Research (CSR), release RL06.3 (\citet{Save_2016_Mascon_paper,Save_2016_Mascon_data}, hereafter referred to as CSR mascons). The mascons are defined on an equal-area geodesic grid with a tile size of 1 degree at the equator. The data are given on a global 0.25-degree grid, in units of EWH. We use the grids with all corrections applied, from which we remove the AOD1B ocean bottom pressure product GAD provided by CSR to undo their restoration of atmosphere and ocean signals over the oceans.

For evaluating the spatial resolution of our predicted H component, we are considering the data fusion TWS product from \citet{Gou_2024_TWS} (hereafter referred to as SeDA TWS). This product is an assimilation of the GRACE mascon solution of the Jet Propulsion Laboratory (JPL) \citep{JPL_Mascon_data} and simulated TWS data predicted by the WaterGAP Hydrology Model (WGHM; \citet{WGHM_paper}). It has been computed by a self-supervised DL strategy that combines the large-scale accuracy of the GRACE data with the fine-scale structure of the WGHM data. The data are given on the continental grid points of a global 0.5-degree grid excluding Antarctica and Greenland, in units of EWHs.

In addition, monthly mass changes given by the altimetry product \citep{Altimetry_data,Altimetry_paper} are used as an independent data source for assessing spatial structures of ice mass change on the Greenland ice sheet. The data are provided in terms of mass change rates in m EWH/month, which were computed by taking into account firn compaction, elastic vertical land motion and GIA. The data are given on a 1 km × 1 km polar stereographic grid covering the Greenland ice sheet. We convert the altimetry-derived mass change rates to monthly EWH fields by temporal integration.

\section{Methods}\label{sec:Methods}

This section describes our signal separation method. Section \ref{subsec:Methods_U_Net} gives a high-level overview of the separation framework and its relationship to a previously published software version. Details on the preprocessing and handling of the data used for training, testing, and validation are provided in Section \ref{subsec:Methods_data_prepro}. Section \ref{subsec:Methods_hyperparameters} describes the hyperparameter setup with respect to neural network training.

\newlength{\schemepx}
\setlength{\schemepx}{\dimexpr 0.97\textwidth / 3384\relax}

\begin{figure}[htb]
    \centering
    \raisebox{-0.5\height}{%
    \begin{overpic}[width=1869\schemepx]{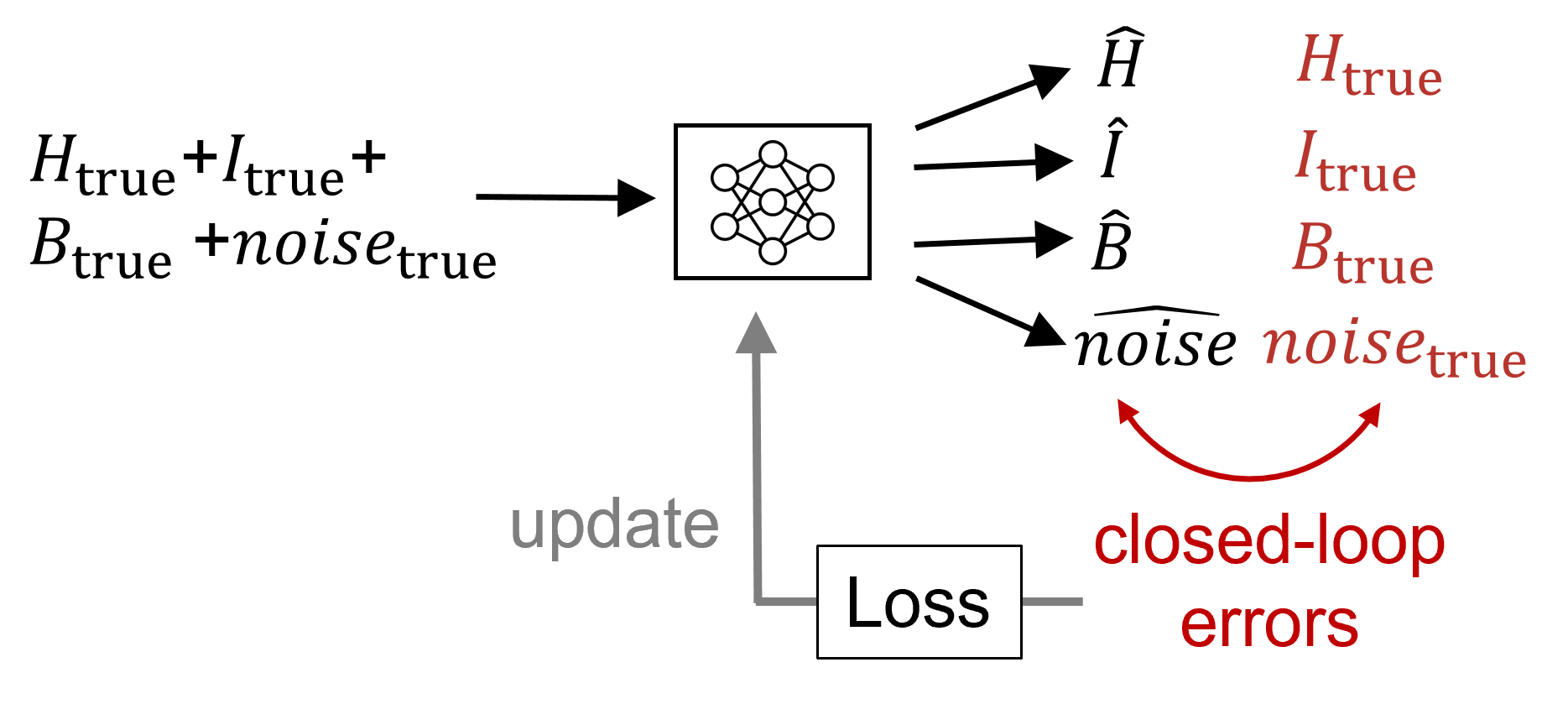}
        \put(0,42){\textbf{(a)}}
    \end{overpic}}%
    \hfill
    \raisebox{-0.5\height}{%
    \begin{overpic}[width=1515\schemepx]{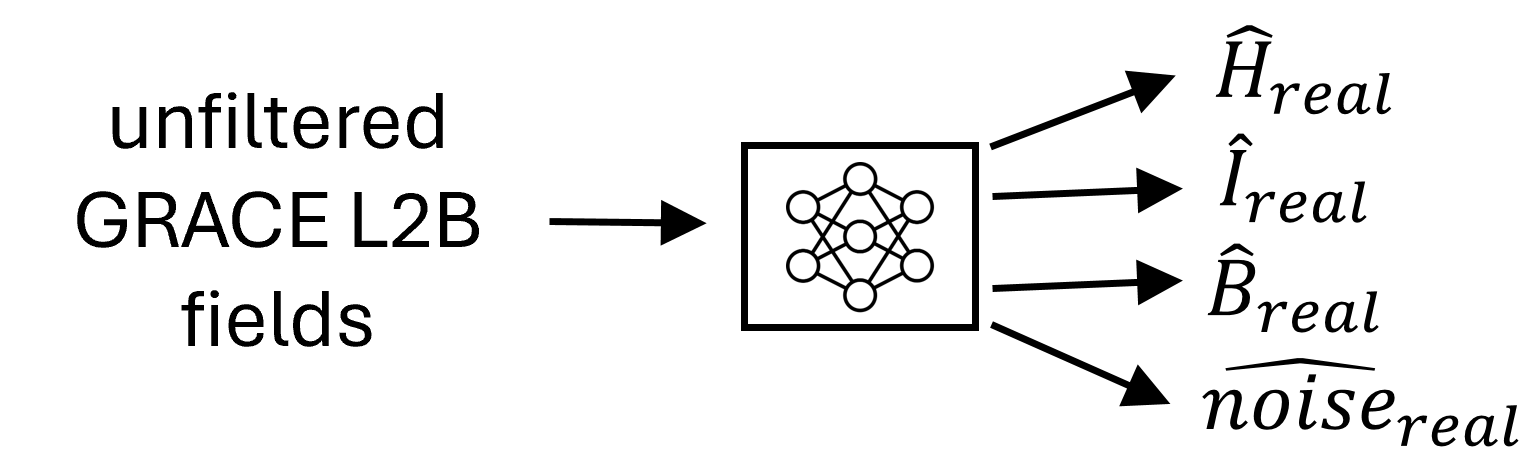}
        \put(0,39.5){\textbf{(b)}}
    \end{overpic}}
    \caption{Training (a) and real-data testing (b) steps of the signal separation approach. The training step builds a separation algorithm by extracting pattern information from synthetic gravity data (components with indices ``true''). Subsequently, real GRACE data are run through the trained algorithm, resulting in the predicted real-data components (with indices ``real'').}
    \label{fig:training_testing_schemes}
\end{figure}

\subsection{Separation framework}\label{subsec:Methods_U_Net}

Our neural network-based separation method follows a two-step approach (cf. Fig. \ref{fig:training_testing_schemes}): The first step extracts pattern information from forward-modeled gravity products (cf. Section \ref{subsec:Data_sim}). The second step applies the found separation model to real GRACE time-variable gravity data (cf. Section \ref{subsec:Data_real}). This approach allows a clear separation of data sources between the model-building step and the subsequent testing step: Prior knowledge about the typical patterns of the individual signal and noise components is extracted from the ESM H, I, and B components and the simulated noise N by supervised neural network training. This means that while pattern and amplitude information of the training data in a statistical sense is considered as a priori knowledge, the training data are not explicitly introduced to reduce specific signals from the observational GRACE data.

The software builds upon the open-source python/Tensorflow gravity separation software \textit{neural-gravity} described by \citet{Heller-Kaikov_CAGEO_2026} and is available at \url{https://github.com/Betty-Heller/neural-gravity-grace}. In the following, we briefly describe it. For details of the features implemented that were not used in the current study, we refer to \citet{Heller-Kaikov_CAGEO_2026}.

The neural network algorithm is trained in a closed-loop environment, where the ground truth of the individual signal components contained in the input sum is known by construction. The algorithm uses a multi-channel U-Net architecture \citep{Ronneberger_2015,Kadandale_2020}, which translates a one-channel image-type input to a multi-channel image-type target. In the present context, the U-Net architecture is beneficial since it combines CNN layers that are able to detect translation-invariant patterns and skip connections between encoder and decoder layers, which are beneficial for extracting location-specific patterns such as the ones dominating the signal components.

Both the input and the target channels have the same dimensions of dim-by-dim, with dim$ = 2^n, n \in \mathbb{N}$, allowing the use of a standard U-Net architecture. The number of target channels is equal to the number of signal components estimated. The noise component is treated as one of the signals and becomes co-estimated as one of the signal components. This approach of co-estimating all signal parts of the input sum of signals instead of only estimating several signal parts of interest has been found to be superior for achieving minimum prediction errors.

The original software \textit{neural-gravity} is structured in three parts: The first part creates input-target pairs based on the synthetic data used for training and closed-loop testing. This is done by expanding the data, originally given as sets of SH coefficients, to global latitude-longitude grids of shape dim-by-dim. The input samples are constructed as the sum of the target channels, which contain the individual signal components. The second part consists of the supervised training of the neural network on the training data (cf. Fig. \ref{fig:training_testing_schemes}). This iteratively improves the internal parameters of the neural network in order to minimize the loss, which is a function of the difference between the predicted and the true signal components. By this procedure, the neural network is trained to extract the individual signal and noise components given their sum and thereby to learn the statistically typical behavior of the individual components, conditioned on their input sum. In the third part, the trained network is applied to the closed-loop testing data (which are a subset of the synthetic dataset that is not used for training) so that the closed-loop prediction errors can be analyzed.

To allow the application of the software to real GRACE-type data, it was expanded by additional code parts creating input samples based on the real GRACE input data and subsequently running them through the trained separation network to generate real-data output grids for the individual components.

Other features added to the original software include the possibility to normalize input and target channels using user-specified normalization factors, the implementation of additional loss terms that can be selectively weighted, the possibility to use a multi-channel input to provide the network with additional context information, and the possibility to use a varying number of signal realizations between the individual components to allow the combination of different numbers of training data samples between the components.

Also, the possibility of extending the longitude axis of the spatial data grids to more than 360 degrees has been introduced to avoid strong discontinuities of the estimated signals at the zero meridian (resulting from the lack of boundary conditions between the left and right image boundaries). Improvements also include the introduction of a learning rate scheduler and an early-stopping mechanism to mitigate overfitting effects. In addition, several improvements were made regarding the structure, robustness, and flexibility of the software, making the code more modular and portable between platforms.

\subsection{Data preprocessing}\label{subsec:Methods_data_prepro}

Both the synthetic data used for training and closed-loop testing the network (cf. Section \ref{subsec:Data_sim}) and the real GRACE data used in the real-data testing step (cf. Section \ref{subsec:Data_real}) are originally given as sets of SH coefficients. In the case of the ESM data, 6-hourly fields of maximum d/o 180 are given, which we average to 30-day periods to reach the same time resolution as the real data. To increase the number of training data samples, 30-day intervals shifted by 7 days are used. The noise data are originally given as 30-day fields parametrized by sets of SH coefficients of maximum d/o 120, which are extended with zero-coefficients up to d/o 180, to have a consistent data format to the ESM data. The GRACE Level 2B data are originally given as 30-day sets of d/o 90 SH coefficients.

While the mismatch between the resolution of the training data and real GRACE data has been addressed in our previous work \citep{Heller_Kaikov_2023_geoAI,Heller_Kaikov_2025_UPLIFT,Heller-Kaikov_CAGEO_2026} by applying a Gaussian filter to the training data, in order to reduce their spatial resolution, this step was omitted in the present study. The reason is that the application of the Gaussian filter not only suppresses the parts of the large-SH degree signal contained in the ESM training data that are not included in the real GRACE testing data, but also dampens parts of the lower-SH degree signal. This was found to produce a bias in the signal amplitudes of our training data compared to the expected real-data signals, leading to an underestimation of signal amplitudes in the real-data predictions. Cutting the SH spectrum at SH degree 90 as an alternative to applying a Gaussian filter was found to introduce Gibbs effects to the training data grids, which are learned by the neural network as part of the signal patterns and therefore deteriorate the predicted signals. For these reasons, it was decided to not reduce the spatial resolution of the training data.

For both the training data for the H, I, B and N components and the real GRACE Level 2B data, the data are grouped into individual data years, and the respective yearly mean signal of each dataset is subtracted from the data. The same is also done for all GRACE data products used for comparison (cf. Section \ref{subsec:Data_real}). This strategy has already been used in the previous closed-loop signal separation studies \citep{Heller_Kaikov_2023_geoAI,Heller_Kaikov_2025_UPLIFT,Heller-Kaikov_CAGEO_2026} and is used to achieve a more homogeneous behavior of the signal components between the individual training data years and also between the data used for training and testing. Reducing the yearly mean is equivalent to placing the reference period with respect to which the anomalous gravity signals are considered in the middle of the individual data years. A consequence of this choice is that only intra-annual signal variations can be considered. Changing this preprocessing choice to also allow for the investigation of longer-term signal variations could be considered, with possible degradations in the separation performance.

As detailed by \citet{Heller-Kaikov_CAGEO_2026}, the first step of the signal separation framework used creates square image-type samples based on the given training data. The code provides several options for doing this, allowing to work with global or regional latitude-longitude grids, or including the time axis, working with latitude-time or time-longitude grids. The sampling strategy determines the axes along which pattern information is exploited for the signal separation. Depending on the particular application, it can be chosen according to the characteristics of the signal of interest, as described by \citet{Heller_Kaikov_2025_UPLIFT}. In the present study, the given sets of SH coefficients of both training data and real GRACE Level 2B test data are expanded to global 512-by-512 grids of surface mass change in terms of EWH, with the rows corresponding to latitudes between -90 and 90 degrees, and the columns corresponding to longitudes between -30 and 390 degrees. The extension of the global longitude axis to an interval larger than 360 degrees has been chosen, as this was found to prevent strong discontinuities of the predicted signals at the zero-meridian.

\subsection{Training hyperparameters}\label{subsec:Methods_hyperparameters}

Our DL algorithm uses a multi-channel U-Net architecture, consisting of several CNN layers and skip connections between the encoder and the decoder part. This architecture allows extracting both general pattern information and positional features from the given 2-D spatial grids. In terms of network architecture and optimizer, the same setup as described by \citet{Heller-Kaikov_CAGEO_2026} is used. 

For the results shown in this study, the network is trained to translate a 1-channel input containing the sum of the components H, I, B, and N to a 4-channel output containing the individual components. For the training, we use a batch size of 1 (as has been shown to be beneficial by \citet{Heller_Kaikov_2023_geoAI}) and an initial learning rate of $5\times10^{-5}$, which is gradually decreased during training. The training was stopped after 25 epochs by an early-stopping criterion (no relative decrease of the validation loss of at least 1\% within 15 epochs); the model with the lowest validation loss, reached after 23 epochs, is used.

The network parameters are determined iteratively during training, with the aim to minimize the loss. The loss is defined as the sum of the component losses,

\begin{equation}
    Loss = \sum_c \frac{\omega_c}{\sum_i \omega_i} L_c
\end{equation}

where $L_c$ is the Mean Squared Error of component $c \in \{H, I, B, N\}$ normalized by a factor of 0.01 m$^2$ (EWH) in the case of the signals H, I and B and the mean squared target signal in the case of the noise component N, respectively. The noise loss is additionally down-weighted by the choice of the weighting coefficients, $\omega_H = \omega_I = \omega_B = 1$, $\omega_N = 10^{-3}$. The down-weighting of the noise loss term has been found to be beneficial for achieving minimal test errors for the signal components in previous work \citep{Heller_Kaikov_2025_UPLIFT}. A further relative weighting of the individual signal losses could be beneficial, e.g., to optimize the retrieval of small-amplitude signal components.

\section{Results}\label{sec:Results}

We evaluate our results by comparing the predictions of our separation algorithm tested on real GRACE Level 2B data with the corresponding GRACE data products provided by \citet{Gravis_paper} that are based on the same Level 2B input data and complementary data products (cf. Section \ref{subsec:Data_real}). Specifically, we evaluate our results on three aspects: The ability of our network to separate signals from noise (cf. Section \ref{subsubsec:Results_real_denoising}), the preservation of small-scale signal parts in the space domain (cf. Section \ref{subsubsec:Results_spatial_res}), and, as a consistency check, the temporal behavior of the predicted signals, since our method performs signal separation based only on space-domain patterns (cf. Section \ref{subsubsec:Results_time_domain}).

All results shown below are produced by the same separation model, with data processing and training parameters as described in Sections \ref{subsec:Methods_data_prepro} and \ref{subsec:Methods_hyperparameters}. The shown results are extracted from the H, I, B and N monthly global grids predicted by our network from the input unfiltered GRACE-FO Level 2B monthly gravity data of the year 2020. Performance metrics of the same separation model on the synthetic test data held out from training are shown in Tab. \ref{tab:closed-loop_errors} in the Appendix.

\subsection{De-noising}\label{subsubsec:Results_real_denoising}

To analyze the de-noising capability of our separation method, we consider the sum of the predicted B, H and I signals, which we interpret as the de-noised Level 2B input signal. This is compared with the VDK-filtered Level 2B data from \citet{Gravis_L2B_data}. The filters VDK8 to VDK1 are of increasing strength \citep{Gravis_paper}. Generally, stronger filters have the advantage of better suppressing the noise in the data but the disadvantage of a stronger signal dampening effect, which especially affects small-scale signal parts. In addition, we consider the CSR mascon product \citep{Save_2016_Mascon_data} for comparison.

To quantify how well the correlated GRACE striping noise is removed from the data by the different methods, we compute the area-weighted root-mean-square (RMS) value across the open ocean (for this, the ocean area was reduced by 6$^\circ$ towards the coasts, to minimize the leakage effect of continental signals). This is done for all 12 months of our real-data test year 2020, after trend and annual signals have been subtracted, similarly to the procedure described by \citet{Meyer_2015} and \citet{Yoomin_2018}. Since we fit and subtract trend and annual signals based on only a 1-year time series instead of a longer time series across all available GRACE or GRACE-FO data periods, the RMS values of the resulting residuals could be smaller than other ocean RMS values reported for GRACE data, since the trend and cosine/sine fit partly absorb noise as well. As all datasets are processed identically, this affects the RMS values of all methods, so the relative differences between the methods are largely preserved.

\begin{figure}
    \centering
     \includegraphics[width=0.8\linewidth]{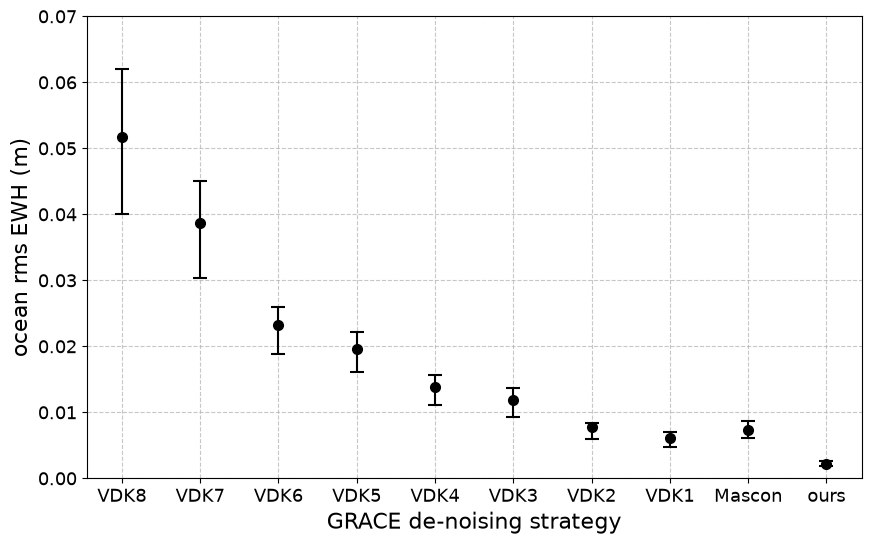}
    \caption{Ocean RMS of monthly GRACE-FO models for the year 2020. The data products VDK8 to VDK1 refer to the filtered Level 2B data obtained from \citet{Gravis_L2B_data}. Mascon refers to \citet{Save_2016_Mascon_data}. The RMS value of the sum of signals B+H+I predicted by our network is shown on the very right. Data points and error bars visualize mean, minimum and maximum RMS values across the RMS values computed for the 12 monthly GRACE-FO fields in 2020.}
    \label{fig:de-noising_ocean_rms}
\end{figure}

Figure \ref{fig:de-noising_ocean_rms} shows the mean of the 12 monthly RMS values, as well as the range of RMS values spanned by the 12 individual monthly values. The decreasing noise energy in the ocean area when choosing stronger filters is clearly visible. Compared to the VDK-filtered data, the ocean RMS of the signal extracted by our method is about 96 to 63\% smaller than the values of the VDK8 to VDK1-filtered results, and 70\% smaller than for the CSR mascon solution.

\begin{figure}
    \centering
    \includegraphics[width=\linewidth]{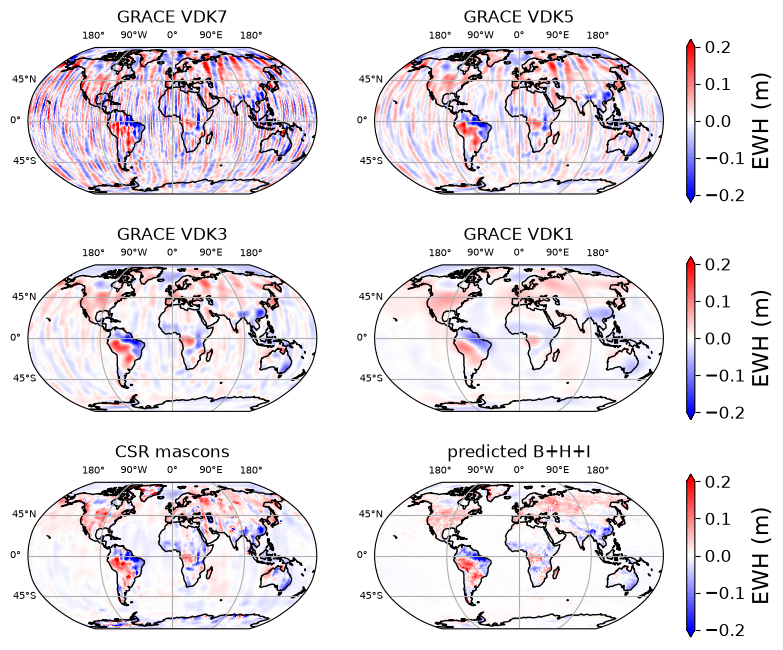}
    \caption{First monthly field of the test year 2020. Shown are the VDK7, VDK5, VDK3 and VDK1-filtered GRACE-FO Level 2B fields from \citet{Gravis_L2B_data}, the CSR mascon product \citep{Save_2016_Mascon_data}, and the sum of the B, H and I signals predicted by our method.}
    \label{fig:de-noising_spatial_plots}
\end{figure}

Part of the variability of the VDK-filtered or mascon GRACE products over the oceans captured by our ocean RMS measure might be non-barystatic ocean mass variability that is not modeled by the AOD1B product and therefore remaining in the Level 2 products. Our method is trained to assign such signals to the noise component, since errors of the AOD1B background model are part of the simulated GRACE-type retrieval errors used as training data for the N component (cf. Section \ref{subsec:Data_sim}). Although part of the reduction in ocean RMS shown by Fig. \ref{fig:de-noising_ocean_rms} might be due to such signals contained in the VDK and mascon products but not in ours, the variability over the oceans captured by the ocean RMS measure is mostly dominated by striping errors, as visualized by Fig. \ref{fig:de-noising_spatial_plots}.

Figure \ref{fig:de-noising_spatial_plots} visualizes the de-striping performance of our method using the example of the first monthly field of the test year 2020. Compared to the less strongly filtered VDK7 and VDK5-filtered products, the de-noised signal derived from our predictions shows clearly reduced north-south-oriented anisotropic striping patterns both in oceanic and continental areas. Compared to the strongly filtered VDK3 and VDK1 products, a much lower effect of signal smoothing and leakage of continental signal to the oceans is visible. The effect of signal smoothing is further evaluated in the next section.

\subsection{Spatial resolution of predicted signals}\label{subsubsec:Results_spatial_res}

While the previous Section \ref{subsubsec:Results_real_denoising} focused on the removal of noise in the data, this and the following section evaluate the predicted signals individually, in the space domain (this section) and in the time domain (Section \ref{subsubsec:Results_time_domain}). 

To investigate our model predictions in the space domain, we compare our predicted H and I signals with the corresponding GRACE data products given by GravIS \citep{Gravis_paper}, which are derived from the same Level 2B input. We compare the datasets regarding the consistency of the shown features as well as their spatial resolution. As reference data to assess small-scale spatial features shown by the data, we use the CSR mascon product \citep{Save_2016_Mascon_data} as an additional GRACE-based product, and the SeDA TWS \citep{Gou_2024_TWS} and altimetry-derived mass change data \citep{Altimetry_data} as high-resolution reference datasets for hydrological and ice mass features, respectively.

\begin{figure}
    \centering
    \includegraphics[width=0.929\linewidth]{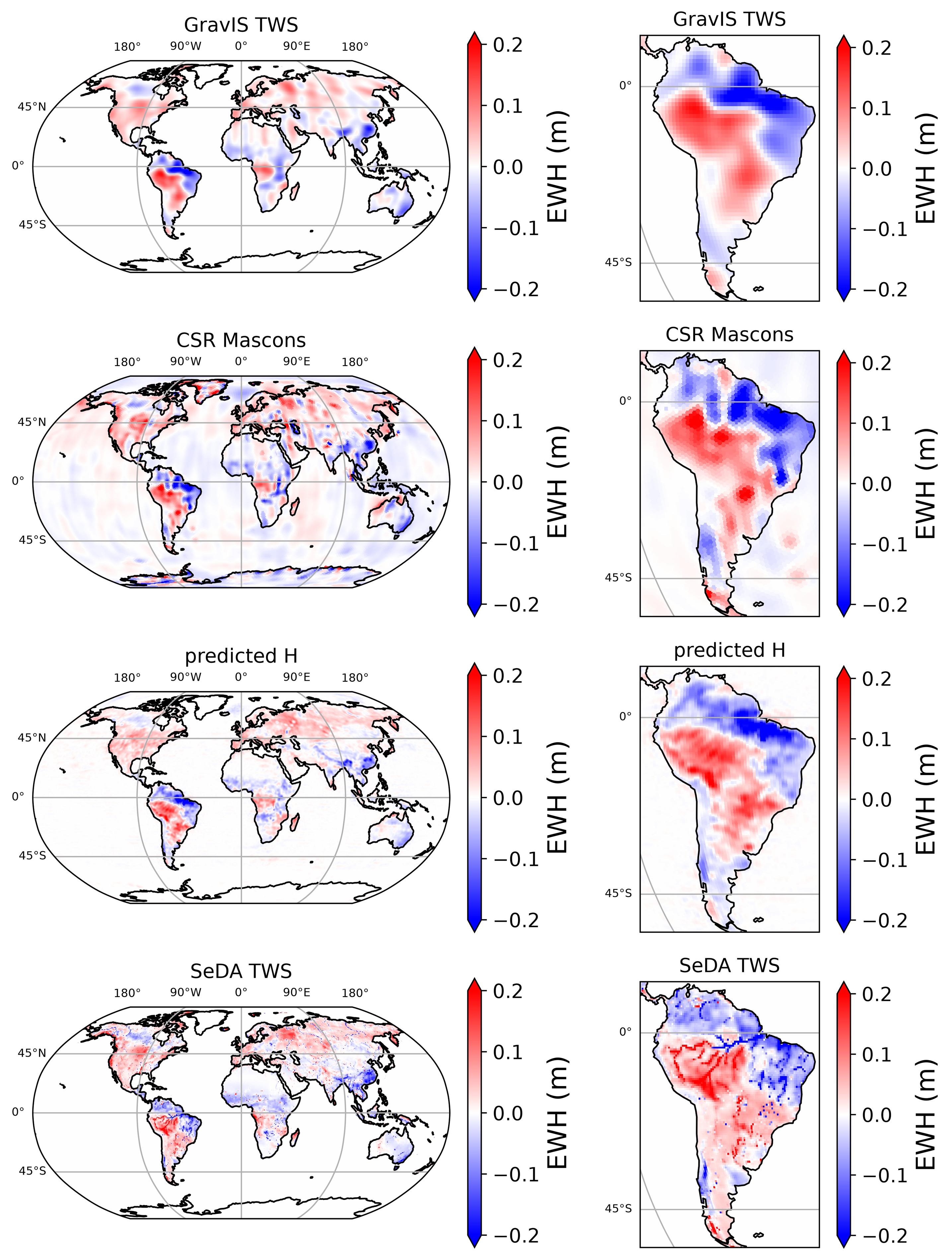}
    \caption{First monthly grid of the test year 2020, of the GravIS TWS product \citep{Gravis_TWS_data}, the CSR mascon product \citep{Save_2016_Mascon_data}, the H signals predicted by our approach, and the SeDA TWS product \citep{Gou_2024_TWS}. The right column shows a regional zoom-in to South America.}
    \label{fig:H_TWS_global_regional_grids}
\end{figure}

Figure \ref{fig:H_TWS_global_regional_grids} shows the first monthly field in the real-data test year 2020, comparing the GravIS TWS data, the CSR mascon product, our predicted H signal and the SeDA TWS product. The large-scale behavior of our prediction in terms of general patterns and amplitude ranges is consistent with the comparison datasets. In some regions, the GravIS TWS and CSR mascon data show some remaining noise energy, e.g., in northern Africa, which is not present in our prediction. In addition, our predicted H signals show more high-resolution structures compared to GravIS TWS and CSR mascon: As shown in the right column of Fig. \ref{fig:H_TWS_global_regional_grids}, our prediction includes small-scale structures that are also shown by SeDA TWS but not by the GravIS TWS product. This could be an effect of the VDK filtering of the Level 2 data performed in the computation of the GravIS TWS product, which suppresses not only noise but also small-scale signal parts.

\begin{figure}
    \centering
    \includegraphics[width=0.6\linewidth]{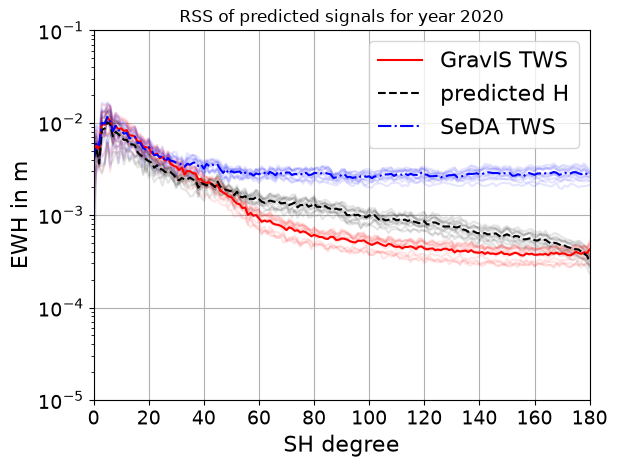}
    \caption{Root-sum-of-squares (RSS) of the hydrological signals predicted by our approach and the TWS data from \citet{Gravis_TWS_data} and \citet{Gou_2024_TWS}, as a function of SH degree.}
    \label{fig:H_TWS_RSS_curves}
\end{figure}

To analyze the signals with respect to their spectral content, we transform the global grids of the considered TWS signal datasets into sets of SH coefficients of d/o 180 and show the corresponding root-sum-of-square (RSS) curves in Fig. \ref{fig:H_TWS_RSS_curves}. The transparent curves correspond to the individual monthly fields of the year 2020, while the thick curves show the average of the thin curves. It can be clearly seen that our predicted H signals have a larger signal power than the GravIS TWS data for SH degrees larger than about 45, which corresponds to spatial features of about 440 km half-wavelength and smaller. Between about SH degree 40 and 60, the RSS curve of the GravIS TWS product shows a steep drop, while the RSS curve of our predicted H signal shows a more continuous descent with increasing degrees. This seems to be an effect of the filtering step applied in the Level 2B-to-3 processing pipeline applied in the computation of the GravIS TWS product, which is avoided in our method, so that small-scale signals contained in the input GRACE-FO data are less dampened. In contrast, the additional signal content of our predicted H signals above SH degree 90, which is not contained in the underlying GRACE-FO input data (cf. Section \ref{subsec:Data_real}), seems to have been learned during training.

\begin{figure}
    \centering
    \includegraphics[width=\linewidth]{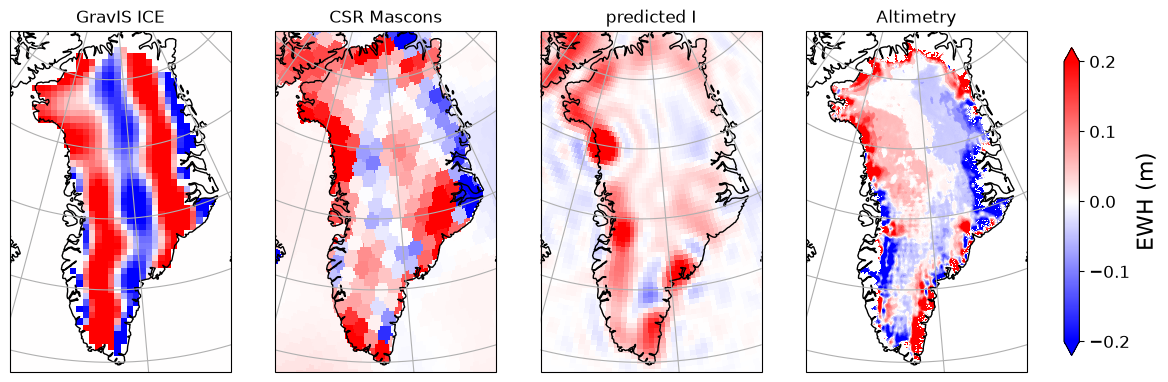}
    \includegraphics[width=\linewidth]{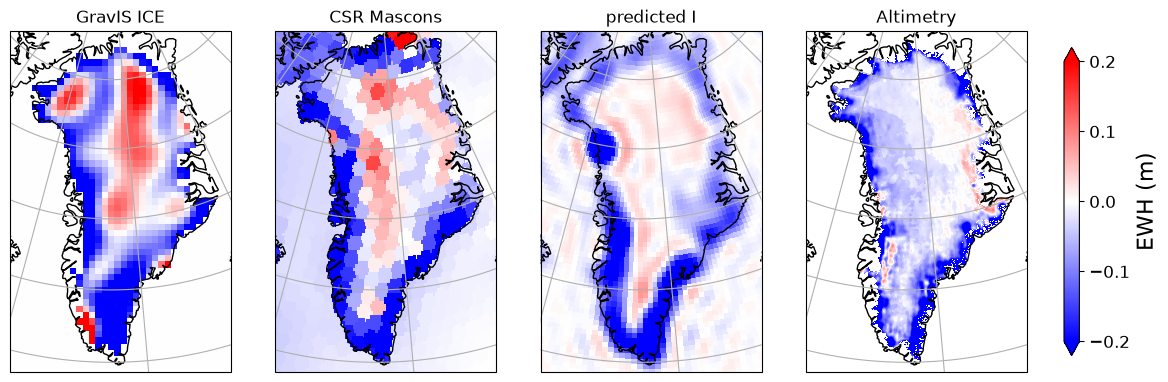}
    \caption{Gravity signals related to ice mass changes in Greenland, for January (top row) and September (bottom row) 2020. From left to right: GravIS ICE data from \citet{Gravis_GRL_ICE_data}, CSR mascon data from \citet{Save_2016_Mascon_data}, prediction of our approach, and altimetry data from \citet{Altimetry_data}.}
    \label{fig:I_ICE_GRL_grid}
\end{figure}

An assessment of our predicted I signals is done in Fig. \ref{fig:I_ICE_GRL_grid}, which shows the GravIS ICE product \citep{Gravis_GRL_ICE_data}, the CSR mascon product \citep{Save_2016_Mascon_data}, our predicted I signals, and mass changes derived from altimetry \citep{Altimetry_data} (cf. Section \ref{subsec:Data_real}). Here, the altimetry product serves merely as a reference for small-scale spatial structures and is not considered regarding the shown absolute ice mass change. 

The GravIS ICE product shows a strong north-south oriented pattern, which is partly related to remaining noise in the data, which we found to be reinforced when subtracting the yearly mean of the dataset, which we consistently perform for all datasets as described in Section \ref{subsec:Methods_data_prepro}. Considering the CSR mascon and altimetry products as references, our predicted I signals show a better agreement compared to the GravIS ICE product in terms of the spatial patterns of intra-annual ice mass variations in Greenland (cf. Fig. \ref{fig:I_ICE_GRL_grid}). This is quantified by comparing the spatial correlations between the datasets for each month of the test year 2020. For this, all datasets are brought to the 50 km stereographic grid of the GravIS ICE product, by block-averaging the 1 km altimetry grid and by bilinearly interpolating the CSR mascons and the predicted I signal. The correlation is then computed over the Greenland ice sheet, defined by the coverage of the altimetry data, with each grid cell weighted by its ice-covered area. The median correlation over the 12 months of 2020 is 0.52 between the predicted I signal and the altimetry data (GravIS ICE: 0.35), and 0.47 between the predicted I signal and CSR mascons (GravIS ICE: 0.34). The predicted I signal shows higher correlations than the GravIS ICE product in 11 of 12 months against the CSR mascons and in 10 of 12 months against the altimetry data.

\subsection{Time-domain consistency}\label{subsubsec:Results_time_domain}

Since our method separates the individual signal and noise components based on their space-domain (latitude-longitude) patterns, each monthly field is processed independently, and no temporal consistency between consecutive months is enforced by the separation. This section therefore investigates whether the predicted H, I, and B signals nevertheless show a consistent time-domain behavior, by comparing them to corresponding GRACE-based Level 3 data products derived from the same input data. As the yearly mean is removed from all datasets (cf. Section \ref{subsec:Methods_data_prepro}), this comparison refers to intra-annual variations. It is intended as a consistency check of the predictions across time rather than an assessment of an optimal time-domain signal separation, which could be improved by explicitly exploiting temporal information in the separation.

\begin{figure}
    \centering
    \includegraphics[width=0.8\linewidth]{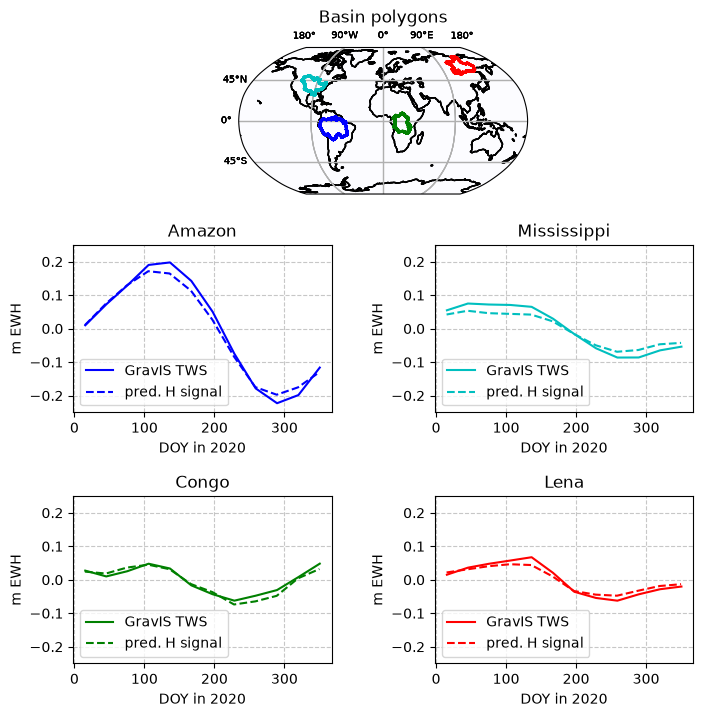}
    \caption{Area-weighted basin averages of the considered hydrological products for four large hydrological basins as defined by \citet{Hydrobasins_paper}, as a function of day of year (DOY) in the year 2020.}
    \label{fig:H_TWS_time_series_basins}
\end{figure}

Figure \ref{fig:H_TWS_time_series_basins} shows the area-weighted basin averages of our predicted H component and the GravIS TWS data for four large hydrological basins defined by \citet{Hydrobasins_paper}, as a function of time. The temporal behavior of the predicted signals is consistent with the reference data, with Pearson correlation coefficients of 0.997 (Amazon), 0.998 (Mississippi), 0.980 (Congo), and 0.991 (Lena). The relative RMS differences between the predicted and the reference time series of 12.9\% (Amazon), 28.5\% (Mississippi), 24.5\% (Congo), and 25.2\% (Lena) mainly reflect differences in the signal amplitudes, with our predicted amplitudes being smaller than those of GravIS TWS for the Amazon, Mississippi and Lena basins, and slightly larger for the Congo basin.

\begin{figure}[htb]
    \centering
    \begin{overpic}[height=0.355\textwidth]{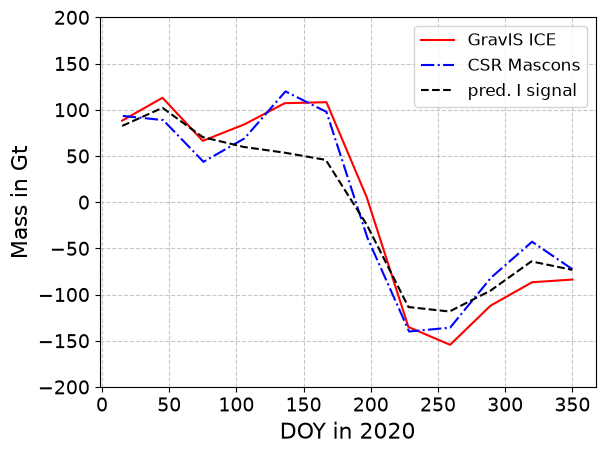}
        \put(2,75){\textbf{(a)}}
    \end{overpic}
    \hfill
    \begin{overpic}[height=0.355\textwidth]{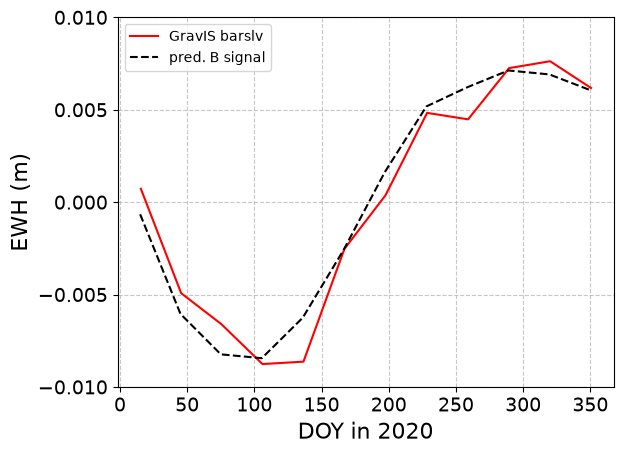}
        \put(2,75){\textbf{(b)}}
    \end{overpic}
    \caption{a) Area-weighted sum of the considered ice mass signals across the Greenland mainland polygon, as a function of time, for the year 2020. b) Area-weighted mean (over the ocean area without the 6$^\circ$ stripe close to the coastlines) of the predicted B signals and the GravIS barslv product.}
    \label{fig:I_GRL_B_ocean_time_series}
\end{figure}

We evaluate the temporal consistency of our predicted I signals by integrating them over the Greenland mainland. This is done by converting the gridded EWH data of the same GRACE-derived datasets as used for Fig. \ref{fig:I_ICE_GRL_grid} to surface mass density (kg m$^{-2}$) and subsequently computing an (area-weighted) sum over the Greenland mainland polygon to obtain mass (Gt). Figure \ref{fig:I_GRL_B_ocean_time_series}a shows the resulting time series. We see a general agreement between our predictions and the reference datasets in terms of amplitude and phase, with Pearson correlation coefficients of 0.98 and 0.96 to the GravIS ICE and the CSR mascon curves, respectively. Part of the differences may arise from the different treatment of the spatial leakage problem in the individual data products.

Finally, we investigate the time-domain behavior of our predicted B signals in Fig. \ref{fig:I_GRL_B_ocean_time_series}b, compared to the GravIS barslv data \citep{Gravis_barslv_data}. For each monthly grid, we bilinearly interpolate our predicted B signals onto the 1$^\circ$ grid on which the GravIS barslv product is given, and compute an area-weighted mean value of both data products over the ocean area excluding a 6$^\circ$ coastal zone. The coastal zone is excluded to avoid the effects of continental signal leakage. The interpolation to the same grid ensures that the averaging is done across the same grid points for both datasets. Since the ocean signals are spatially smooth, interpolation effects are negligible. The resulting time series of the two data products agree well with a Pearson correlation coefficient of 0.984 and a relative RMS difference of 18.3\%.

\section{Discussion}\label{sec:Discussion}

In terms of the elimination of noise, the results presented in Section \ref{sec:Results} show that our method reduces the open-ocean RMS, which is commonly used to quantify the noise level in GRACE Level 2 data, by at least 63\% compared to the VDK-filtered products VDK1 to VDK8 \citep{Horvath2018_VDK,Gravis_paper}. This suggests that CNN-based architectures can suppress correlated GRACE noise more effectively than VDK filtering. At the same time, small-scale signals are better preserved: Regarding the TWS signals, our method seems to better preserve small-scale signals of half-wavelengths of about 440 km and smaller compared to the corresponding GravIS TWS product. We attribute this to the fact that no classical statistical de-noising filter is applied, which attenuates small-scale signals to some extent. Regarding ice mass change in Greenland, we find that our method estimates intra-annual signals with much reduced noise amplitudes and better spatial localization within the Greenland ice sheet compared to the corresponding GravIS ice mass grid product. The spatial structures found in the predicted TWS and ice mass signals are largely confirmed by the structures shown by the downscaled GRACE/WGHM TWS product SeDA and GRACE mascon and altimetry data products, respectively. Beyond these small-scale differences, the predicted signal components show good agreement with corresponding Level 3 data products based on the same input data.

The performance of our signal separation method relies on training data that represent the real signal and noise statistics well and the good performance of CNNs in solving pattern recognition tasks. The ability of such networks to detect recurring local patterns, such as the north–south stripes that dominate the GRACE noise, irrespective of their position, was already shown to be beneficial for de-noising GRACE data by \citet{Heller_Kaikov_2025_UPLIFT}, using a closed-loop environment.

Although our method separates the individual signal and noise components based on their typical patterns in the space domain only, good consistency between our predicted signals and the considered reference datasets is achieved in the time domain as well. This indicates that the spatial separation of individual monthly fields yields temporally coherent signals, although no temporal information is used. However, depending on the amplitude and space-time behavior of the target signal of interest, an additional consideration of time-domain patterns and possibly an introduction of additional prior knowledge about the individual signals' characteristics may be necessary, as noted by \citet{Heller_Kaikov_2025_UPLIFT}.

A limitation of the method is its focus on intra-annual signal variations, which was chosen to align the signal amplitudes of training and test samples more closely. However, this prevents the consideration of longer-term processes in the predicted data. 

In general, due to the underlying supervised learning approach, the performance of our method depends to some extent on how well the used synthetic training data represent the behavior of the real-world signal and noise components contained in GRACE data: Signals not represented in the training data may be missed or attributed to other components, depending on how strongly they resemble learned patterns. Differences between the signal amplitudes of the training data and the real-world signals may lead to amplitude biases in the predictions, which might partly explain the differences in basin-averaged TWS amplitudes compared to the GravIS TWS product (Section \ref{subsubsec:Results_time_domain}).

\section{Conclusions and Outlook}\label{sec:Conclusions_outlook}

This study demonstrates the potential of incorporating DL algorithms into GRACE data processing to better exploit the information content of GRACE data, using Level 2B-to-3 processing as an example. This is done by applying a signal separation method that so far has only been tested in a synthetic closed-loop environment \citep{Heller-Kaikov_CAGEO_2026} to real GRACE data. The method covers both the suppression of the strong GRACE striping noise and the extraction of hydrological, ice mass, and barystatic sea level signals in a single co-estimation step, using unfiltered Level 2B data as input.

Compared to complementary data products that are based on the same GRACE input data, our signal separation method showed benefits especially regarding the elimination of GRACE striping noise, with a reduction of 63--96\% in ocean RMS compared with standard decorrelation filters VDK1 to VDK8. Regarding the preservation of small-scale signals, we found less smoothing of TWS signals of half-wavelengths of 440 km and shorter as well as a better spatial localization of intra-annual ice mass signals in Greenland compared with complementary GravIS Level 3 data products. The predicted signal components are consistent with established Level 3 products at large scales and in the time domain.

Several method improvements are planned as part of future research: Since the signal and noise components to be separated show characteristic patterns not only in space but also in the time domain, extending the pattern recognition abilities of our algorithm to exploit the full 3-D spatio-temporal information contained in the training data is expected to improve the separation performance of the network. Also, a modification of the current approach to also include inter-annual variations of the signals is planned, to allow the usage of our predictions for considering longer-term processes as well. Furthermore, additional studies are needed to assess to what extent the network training needs to be adapted to detect extreme events and out-of-distribution signal behavior.

Although this study investigated the application of the signal separation method by \citet{Heller-Kaikov_CAGEO_2026} to unfiltered GRACE Level 2B data, the method could also be applied in earlier GRACE processing stages: Once extended to include time-domain patterns and inter-annual signal variations, the separation method could be used to co-estimate GIA signals from Level 2A data. In case of estimating sub-monthly gravity signals from satellite gravity data, the method could also be used to estimate a multi-day average residual to the AOD1B model applied during Level 1B-to-2A processing as an additional signal component. With this, the method could possibly help improve physical background models applied in GRACE data processing. This could especially become relevant in view of upcoming gravity missions: GRACE-Continuity (GRACE-C; \citet{Wiese_2022}) and the NGGM, forming the double-pair constellation MAGIC, are expected to both extend the data record of time-variable gravity data beyond GRACE and GRACE-FO and provide data of improved spatial and temporal resolution. 

Further benefits of the presented method regarding upcoming satellite gravity missions are expected regarding de-noising: Our approach has the advantage that the needed location- and wavelength-dependent filter strength is directly learned by the neural network from the respective noise training data. This leads to a filtering behavior that is dedicated to the data of a specific satellite mission. This could especially be useful for the de-noising of data from future satellite gravity missions such as MAGIC, which are expected to have a different noise behavior than GRACE and GRACE-FO data, both in terms of the amplitudes (which are also expected to be latitude-dependent) and the patterns of the noise \citep{Haagmans_2020,Heller-Kaikov_2023_MAGIC}.

Future work includes applying our separation method for sub-separating the signals of hydrological compartments included in the TWS signal, such as soil moisture, surface water, groundwater and snow. The resulting data products could be relevant for hydrological applications, as well as for the comparison and possibly validation of complementary datasets such as the Global Gravity-based Groundwater Product G3P \citep{G3P_paper}.

In summary, our study demonstrates how a CNN-based pattern recognition algorithm can be used for jointly de-noising and separating GRACE time-variable gravity data, with particular benefits for noise suppression and the preservation of small-scale signals. The resulting Level 3 data products can complement existing GRACE Level 3 products, in particular as a benchmark for assessing de-noising and the preservation of small-scale signals.

\begin{appendices}

\section{Closed-loop test results}\label{secA1:closed-loop}

Table \ref{tab:closed-loop_errors} lists the prediction errors of the same separation model used for the real-data results shown in Section \ref{sec:Results} on the synthetic test data held out from training, i.e., the data of the year 2020. It summarizes grid-wide RMS averages of the ground truth and the predictions of the individual signals, as well as their relative prediction error. Depending on the target signal, relative prediction errors of 24 to 35\% are reached. Table \ref{tab:closed-loop_errors} also gives insights into the variability of the results if using different random seeds for the random operations in the training, in the form of standard deviations across the realizations.

\begin{table}
\caption{Root-mean-square (RMS) performance of the trained model (random seed 42) on the synthetic test year 2020. RMS values are given in mm EWH. The uncertainties are the standard deviations over 4 models trained with different random seeds (42, 0, 21, 10).}
\label{tab:closed-loop_errors}
\begin{tabular}{lccc}
\toprule
 & B & H & I \\
\midrule
rms(true signal) (mm) & 6.65 & 34.59 & 14.82 \\
rms(error) (mm) & 1.62 $\pm$ 0.06 & 10.03 $\pm$ 0.08 & 5.18 $\pm$ 0.02 \\
rms(error)/rms(true signal) & 0.244 $\pm$ 0.009 & 0.290 $\pm$ 0.002 & 0.349 $\pm$ 0.001\\
\bottomrule
\end{tabular}
\end{table}

\end{appendices}

\backmatter

\section*{Statements and Declarations}

\bmhead{Acknowledgements}
BH thanks the ETH Space Geodesy group for helpful discussions on the study design and validation of the results. MS acknowledges the provision of supercomputing resources by the Leibniz Supercomputing Centre (LRZ; Adress: Boltzmannstraße 1, 85748 Garching bei München, Germany).

\subsection*{Competing interests}
The authors declare no competing interests.

\subsection*{Author Contributions}
BH conceptualized the study with input from MS, RP and BS. BH developed the separation method, implemented the code, preprocessed the data, trained the neural network, validated the results and prepared the figures. MS provided the simulated GRACE-type noise used for training. BS supervised the project. All authors discussed the results. BH wrote the original draft, and all authors reviewed and edited the manuscript. All authors read and approved the final manuscript.

\subsection*{Data Availability}
The global grids for the H, I, B signals for the year 2020 predicted based on the unfiltered COST-G RL02 Level 2B data and presented in this study, together with the GRACE-FO input data, are available at \url{https://doi.org/10.3929/ethz-c-000811450}. The ESM 3.0 data used for training are available at \url{https://isdc-data.gfz.de/future_missions/esaesm/ESAESM3/mtmshc/}. The simulated GRACE-type noise realizations are available from Marius Schlaak upon request. The COST-G RL02 Level 2B data are available at \url{https://doi.org/10.5880/COST-G.GRAVIS_02_L2B}. The GFZ GAC RL06.3 data are available at \url{https://doi.org/10.5880/GFZ.GRACEFO_06_GAC}. The CSR RL06.3 mascons are available at \url{https://doi.org/10.15781/cgq9-nh24}. The GravIS Level-3 products are available at \url{https://gravis.gfz.de/}. The GRACE SeDA TWS data are available at \url{https://doi.org/10.3929/ethz-b-000648738}. The altimetry-derived smoothed monthly Greenland ice sheet elevation changes are available at \url{https://datadryad.org/dataset/doi:10.5061/dryad.s4mw6m9dh}.

\subsection*{Code Availability}
The code used in this study is available at \url{https://github.com/Betty-Heller/neural-gravity-grace}. It builds upon the software neural-gravity (\url{https://github.com/Betty-Heller/neural-gravity}).

\subsection*{Statements on AI Use}
AI models were used for language editing of the manuscript and to assist in writing individual software functions. All outputs were reviewed and verified by the authors, who take full responsibility for the content of this publication.

\subsection*{Funding}
No funding was received for conducting this study.

\subsection*{Ethics approval and consent to participate}
Not applicable.

\subsection*{Consent for publication}
Not applicable.

\bibliography{sn-bibliography}

\end{document}